\documentclass[journal]{IEEEtran}
\usepackage{amsmath,amsfonts}
\usepackage{algorithmic}
\usepackage{array}
\usepackage[caption=false,font=normalsize,labelfont=sf,textfont=sf]{subfig}
\usepackage{textcomp}
\usepackage{stfloats}
\usepackage{url}
\usepackage{verbatim}
\usepackage{graphicx}
\usepackage{booktabs}
\usepackage{tabularx}
\usepackage[table]{xcolor}
\usepackage{multirow}
\definecolor{FAMEHighlight}{HTML}{E3ECFF}
\def\BibTeX{{\rm B\kern-.05em{\sc i\kern-.025em b}\kern-.08em
    T\kern-.1667em\lower.7ex\hbox{E}\kern-.125emX}}
\usepackage{balance}
\begin{document}
\title{Adapting Speech Foundation Models for Target-Speaker ASR via Prefix-Based Enrollment--Mixture Attention}

\author{Yushi Wang, Xiaobin Rong, Zeyan Song, Jun Gao, and Jing Lu%
\thanks{Yushi Wang, Xiaobin Rong, Zeyan Song, Jun Gao, and Jing Lu are with the Key Laboratory of Modern Acoustics, Nanjing University, Nanjing 210093, China, and also with the NJU-Horizon Intelligent Audio Lab, Horizon Robotics, Beijing 100190, China (e-mail: \{yushi.wang, xiaobin.rong, zeyan.song, jun.gao\}@smail.nju.edu.cn; lujing@nju.edu.cn).}}

\markboth{IEEE TRANSACTIONS ON AUDIO, SPEECH AND LANGUAGE PROCESSING,~Vol.~XX, No.~XX, December~2026}%
{Wang \MakeLowercase{\textit{et al.}}: Adapting Speech Foundation Models for Target-Speaker ASR via Prefix-Based Enrollment--Mixture Attention}

\maketitle

\begin{abstract}
Target-speaker automatic speech recognition (TS-ASR) requires a model to identify a designated speaker and recognize their speech within an acoustic mixture. Adapting speech foundation models (SFMs) for TS-ASR has largely focused on designing intricate conditioning modules, while overlooking a fundamental question: \emph{what makes a pretrained SFM inherently suitable for TS-ASR?} To investigate this, we propose FAME (Foundation model Adaptation for Enrollment--Mixture Encoding), a straightforward and effective framework for adapting an SFM to produce target-speaker-conditioned representations for transcription by a frozen large language model decoder. Its core mechanism, Prefix-based Enrollment--Mixture Attention (PEMA), prepends enrollment frames to mixture frames and repurposes the pretrained self-attention layers for bidirectional cross-sequence interaction, leveraging pretrained speech modeling capabilities without introducing any new parameters. We systematically compare four speech foundation models across acoustically self-supervised (HuBERT, WavLM) and text-supervised (Whisper, AuT) paradigms. Notably, WavLM consistently outperforms the other backbones—including Whisper—under different conditioning methods. Probing and adaptation experiments further show that frozen representations perform poorly, highlighting the importance of adapting pretrained speech modeling capabilities to the target task. We also introduce a transcript-based speaker error rate (SER) to complement word error rate (WER) in assessing target-speaker selection. On LibriMix and LibriSpeechMix, FAME-WavLM achieves an overall WER of 4.64\% and SER of 0.45\%, with the lowest WER across all six test conditions among the evaluated systems. Further evaluation on AMI-SDM and NOTSOFAR-1 demonstrates competitive performance on real-world meeting transcription. Our code and pretrained models are publicly available at \url{https://github.com/wangyushi2025/FAME}.
\end{abstract}


\section{Introduction}
\IEEEPARstart{L}{arge-scale} foundation models\cite{FM} pretrained on massive, diverse datasets learn general-purpose representations that transfer effectively across downstream tasks, driving advances in computer vision and natural language processing\cite{dinov2,t5}. In speech processing, pretrained speech foundation models (SFMs) commonly serve as upstream encoders paired with lightweight, task-specific downstream models, enabling strong performance on a variety of speech tasks\cite{superb,superb-sg}. Another paradigm integrates SFMs as speech encoders within large audio-language models (LALMs), connecting speech perception with the language understanding and generation capabilities of large language models\cite{salmonn,slm,sfm&llm}.

Based on the supervision used during pretraining, we focus on two main categories of speech foundation models: acoustically self-supervised SFMs and text-supervised SFMs. Acoustically self-supervised models, such as HuBERT\cite{hubert} and WavLM\cite{wavlm}, derive learning targets from speech signals and learn representations through objectives such as masked prediction and contrastive learning, without relying on textual supervision\cite{ssl}. Text-supervised models, exemplified by the Whisper encoder\cite{whisper} and the AuT encoder from the Qwen3 model family\cite{qwen3asr}\cite{qwen3omni}, learn speech representations from paired audio–text data through text generation tasks such as speech recognition. These distinct pretraining paradigms may yield different model properties, affecting their suitability for downstream tasks. This motivates a systematic investigation of pretrained SFM selection for specific speech-related tasks.

Automatic speech recognition (ASR) is a core task in speech processing. Recent advances in SFMs and LALMs have substantially improved ASR performance and generalization capability\cite{USM,mega-asr,omni-asr}. However, everyday communication often involves multiple speakers, with frequent speaker turns and overlapping speech that remain challenging for conventional ASR systems in cocktail-party environments\cite{chime6,css}. Target-speaker ASR (TS-ASR) addresses this challenge by leveraging target-speaker cues to selectively transcribe the desired speaker while suppressing interfering speech\cite{e2espeakerbeam,tsasr-conformer}. By treating each participant as the target speaker in turn and aggregating the resulting transcripts, TS-ASR also offers a practical pathway toward multi-talker ASR (MT-ASR)\cite{dicow}. Recent studies have increasingly focused on adapting SFMs for TS-ASR by incorporating conditioning cues such as enrollment speech\cite{sq-whisper,sase,whisper-prompt,muse-tsasr} or target-speaker voice activity detection (VAD) labels\cite{dicow,tellwhisper,sortformer}. While choosing an appropriate pretrained SFM serves as the basis for achieving superior performance, prior works have mostly neglected this factor in favor of designing elaborate target-speaker cue injection mechanisms.

For example, \cite{sq-whisper,whisper-prompt,se-dicow,whisper-ss-tti} build on the Whisper framework and naturally inherit its pretrained speech encoder. Whisper's text-supervised pretraining focuses on predicting text tokens\cite{whisper}. It does not explicitly require speaker identity modeling and may therefore encourage speaker-invariant representations. Enrollment-conditioned TS-ASR, however, requires more than linguistic content recognition: it must disentangle overlapping acoustic details from concurrent utterances, capture speaker identity cues from enrollment audio, and perform speaker–content binding to associate the target speaker with their spoken content in the mixture. In contrast, WavLM\cite{wavlm} predicts high-level pseudo-labels derived from the original acoustic signals and learns to model speech content under interference by introducing interfering speech during pretraining. This design may provide useful capabilities for speaker modeling and overlapping speech processing, potentially aligning more closely with the demands of TS-ASR. These differences motivate two central research questions: Do SFMs that excel at single-speaker ASR also transfer effectively to TS-ASR? What makes a pretrained SFM inherently suitable for TS-ASR?

To investigate these questions, we propose FAME (Foundation model Adaptation for Enrollment--Mixture Encoding), a unified framework that adapts SFMs for enrollment-conditioned TS-ASR. At the core of FAME is PEMA (Prefix-based Enrollment--Mixture Attention), an architecture-preserving mechanism that repurposes the pretrained self-attention layers of an SFM to jointly process enrollment and mixture speech, yielding target-speaker-conditioned representations for downstream LLM-based transcription. Using FAME as a controlled testbed, we conduct a systematic study across four representative SFMs spanning distinct pretraining paradigms: acoustically self-supervised models (HuBERT and WavLM) and text-supervised models (the Whisper encoder and the AuT encoder). Alongside PEMA, we also evaluate conventional cross-attention conditioning to examine how different enrollment injection strategies interact with the underlying backbone.

Beyond end-to-end benchmarking, we conduct a fine-grained, layer-wise probing analysis to dissect what makes a speech encoder truly suitable for TS-ASR. Specifically, we evaluate intermediate capabilities directly relevant to multi-talker processing: overlapped speech speaker identification (SID), phoneme recognition (PR), and speech separation (SS). Interestingly, the probing results reveal a striking discrepancy: when the SFM backbones are kept frozen, diverse models exhibit surprisingly comparable static performance across these probing tasks, despite their contrasting pretraining objectives. These static feature gaps alone fail to fully account for the substantial end-to-end performance disparities observed after adaptation. Instead, unfreezing the encoders during target-speaker fine-tuning unlocks dramatic performance gains. This finding suggests that the true value of an SFM lies not merely in its off-the-shelf static representations, but in its adaptability—how effectively its pretrained speech modeling capabilities can be unleashed and re-aligned via task-oriented optimization. Consequently, our analysis highlights the necessity of evaluating SFMs as adaptable architectures rather than static feature extractors for complex multi-talker environments.

Furthermore, recognizing that standard word error rate (WER) conflates acoustic recognition errors with speaker confusion, we introduce speaker error rate (SER) to explicitly quantify whether the model transcribes the intended speaker at the text level. Extensive experiments on a suite of multi-talker benchmarks synthesized from LibriSpeech demonstrate that our best-performing configuration achieves state-of-the-art results on both WER and SER.

\section{Related Work}
\subsection{Target-Speaker ASR}

Target-speaker automatic speech recognition (TS-ASR) aims to transcribe a designated speaker from a multi-talker acoustic mixture using auxiliary information. Here, we focus on enrollment utterances and speaker embeddings as target-speaker cues. Early studies primarily relied on task-specific architectures and custom supervised training objectives, incorporating target-speaker conditioning into ASR models or introducing auxiliary losses to improve speaker-discriminative modeling \cite{e2espeakerbeam,tsasr-conformer,auxInterSpeaker,tsasr-transducer}. By integrating target-speaker feature extraction and recognition within a unified framework, these approaches mitigate error propagation and the mismatch between extraction and recognition objectives in cascaded TSE–ASR systems. They establish a foundation for target-speaker-conditioned acoustic modeling, although their capabilities remain closely tied to task-specific architectures and supervision.

With the development of speech foundation models (SFMs), recent studies have explored transferring pretrained speech representations to TS-ASR through two broad approaches: downstream conditioning on SFM features and conditioning within SFMs.

The first approach uses pretrained SFMs as static feature extractors and introduces target-speaker conditioning in subsequent networks. For example, \cite{investigation_tssp} combines a learnable weighted sum of multilayer representations from a frozen SSL model with enrollment-derived speaker embeddings, followed by a downstream Conformer recognizer. TS-SUPERB \cite{ts-superb} extends this approach to a unified evaluation framework covering various target-speaker speech processing tasks. CALM \cite{calm} extracts speech features using WavLM Large and applies FiLM-based speaker conditioning within a downstream Conformer, together with dynamic vocabulary-based contextual biasing. These methods demonstrate the value of pretrained SFM representations for target-speaker processing, while placing target conditioning after SFM feature extraction and assigning target selection and recognition to additional downstream networks.

The second approach incorporates target-speaker conditioning within pretrained SFMs. \cite{whisper-prompt} freezes the Whisper backbone and introduces speaker embeddings and learnable prompts into the encoder, together with soft prompts in the decoder. \cite{whisper-ss-tti} inserts a Sidecar separation module into the frozen Whisper encoder and uses a target-talker identification module to select the desired representation stream. \cite{sq-whisper} employs a specialized Q-Former with enrollment-conditioned learnable queries to retrieve target-speaker information from mixture features, producing speaker prompts for both the encoder and decoder. \cite{se-dicow} combines diarization conditioning with self-enrollment, selecting a target-speaker segment from the conversation and incorporating its representations through layer-wise cross-attention. These studies demonstrate that explicit conditioning mechanisms can effectively adapt pretrained models for target-speaker selection.

Complementary to downstream adaptation, another research direction embeds target-speaker awareness directly into the pretraining phase. \cite{ts-hubert} concatenates enrollment and mixture speech along the temporal dimension after a shared CNN front-end, performing joint Transformer modeling driven by target-aware mask prediction. \cite{selective-hubert} further incorporates speaker-embedding-driven conditional layer normalization and dual-path training. These approaches necessitate training models from scratch on specialized multi-talker corpora, limiting their flexibility in leveraging a broad range of off-the-shelf SSL models.

More recently, LLM-based ASR has opened new avenues for target-speaker processing. Systems such as \cite{mt-llm,xiaomi-cocktail,thinking-cocktail} integrate speaker-conditioned representations or prompt adaptation with LLM decoders. However, many existing LLM-centric frameworks delegate the primary burden of target extraction to the LLM decoder, forcing the language model to simultaneously handle acoustic target selection and text decoding.

Unlike downstream conditioning methods that isolate target conditioning to external modules, or specialized pretraining pipelines that require training from scratch, FAME bridges the gap by directly adapting existing pretrained SFMs into target-speaker expert extractors. Sharing the temporal-concatenation philosophy with TS-HuBERT, FAME repurposes pretrained self-attention layers via PEMA without requiring a dedicated pretraining stage. Furthermore, unlike LLM-heavy designs where the decoder shoulders target extraction, FAME encapsulates target selection entirely within the adapted SFM backbone, leaving the downstream frozen LLM dedicated solely to robust text decoding.

\subsection{Speech Foundation Models and Pretraining Paradigms}

We consider four representative speech foundation models (SFMs) in our experiments, as described below.

{\bf{HuBERT:}} HuBERT\cite{hubert} comprises a convolutional feature encoder followed by a bidirectional Transformer. It learns speech representations by masking spans of acoustic features and predicting discrete pseudo-labels obtained through offline K-means clustering. The labels are initially derived from MFCCs and subsequently refined by clustering intermediate model representations. This iterative masked prediction framework captures acoustic structure and contextual dependencies without transcriptions. We use HuBERT Large\footnote{\url{https://huggingface.co/facebook/hubert-large-ll60k}}, pretrained on approximately 60k hours of unlabeled audiobook speech from Libri-Light.

{\bf{WavLM:}} WavLM\cite{wavlm} adopts an architecture similar to HuBERT, incorporating gated relative position bias into Transformer self-attention. Its pretraining combines masked prediction with denoising: some inputs are corrupted with noise or interfering speech, while prediction targets remain the pseudo-labels of the original speech. We use WavLM Large\footnote{\url{https://huggingface.co/microsoft/wavlm-large}}, pretrained on approximately 94k hours of audio comprising Libri-Light, GigaSpeech and VoxPopuli. This combination of denoising and diverse pretraining data supports both content modeling and speaker-related tasks, providing relevant priors for multi-speaker speech processing.

{\bf{Whisper Encoder:}} Whisper\cite{whisper}\footnote{\url{https://huggingface.co/openai/whisper-medium}} is an encoder–decoder Transformer jointly trained on approximately 680k hours of multilingual audio through weak supervision. Its encoder processes log-Mel features using two convolutional layers for temporal downsampling, followed by sinusoidal positional embeddings and bidirectional Transformer blocks. Pretraining uses an autoregressive cross-entropy objective for tasks including speech recognition and translation, shaping the encoder’s representations through text supervision rather than masked acoustic prediction. We use the multilingual Whisper medium encoder.

{\bf{AuT Encoder:}} The Audio Transformer (AuT) encoder used in Qwen3-ASR\cite{qwen3omni,qwen3asr} comprises three Conv2D downsampling blocks followed by self-attention layers, converting 100-Hz FBank features into 12.5-Hz representations. AuT is initially pretrained within an encoder–decoder framework on approximately 40M hours of pseudo-labeled ASR data. Its encoder is subsequently integrated with an LLM for Omni pretraining and ASR-specific optimization. We use the AuT encoder from the Qwen3-ASR-1.7B checkpoint, whose representations are shaped primarily by large-scale speech-to-text supervision.

Our experiments show that using these SFMs as static feature extractors with downstream target-speaker conditioning yields relatively weak TS-ASR performance, with limited differences across the aforementioned models. In contrast, adapting the SFMs within FAME substantially improves performance and reveals pronounced differences among models. These findings suggest a distinction between exploiting the information accessible in pretrained representations and adapting the speech modeling capabilities encoded in pretrained weights. We distinguish these two aspects as follows.

\emph{Pretrained representation accessibility} refers to the extent to which task-relevant information encoded in an SFM’s output representations can be decoded and utilized by downstream models. Existing SFM analyses have largely examined this aspect through probing performance or statistical properties of the representations\cite{cca,pasad-etal-2024,ashihara2024self,he-etal-2025,peng2024probing}.

\emph{Pretrained speech modeling capabilities} of an SFM encompass the acoustic and linguistic knowledge and processing abilities acquired during pretraining, prior to adaptation to a specific downstream task such as TS-ASR. Encoded in the pretrained weights, these capabilities not only support effective speech representation extraction but, more importantly, provide a foundation for task-specific modeling through adaptation.

Our analyses highlight the effectiveness of harnessing pretrained speech modeling capabilities through SFM adaptation for TS-ASR. The performance differences among the adapted models further suggest that their capabilities may be related to their pretraining paradigms.

\section{The FAME Framework}
\label{sec:method}

\begin{figure*}[t]
  \centering
  \includegraphics[width=\textwidth]{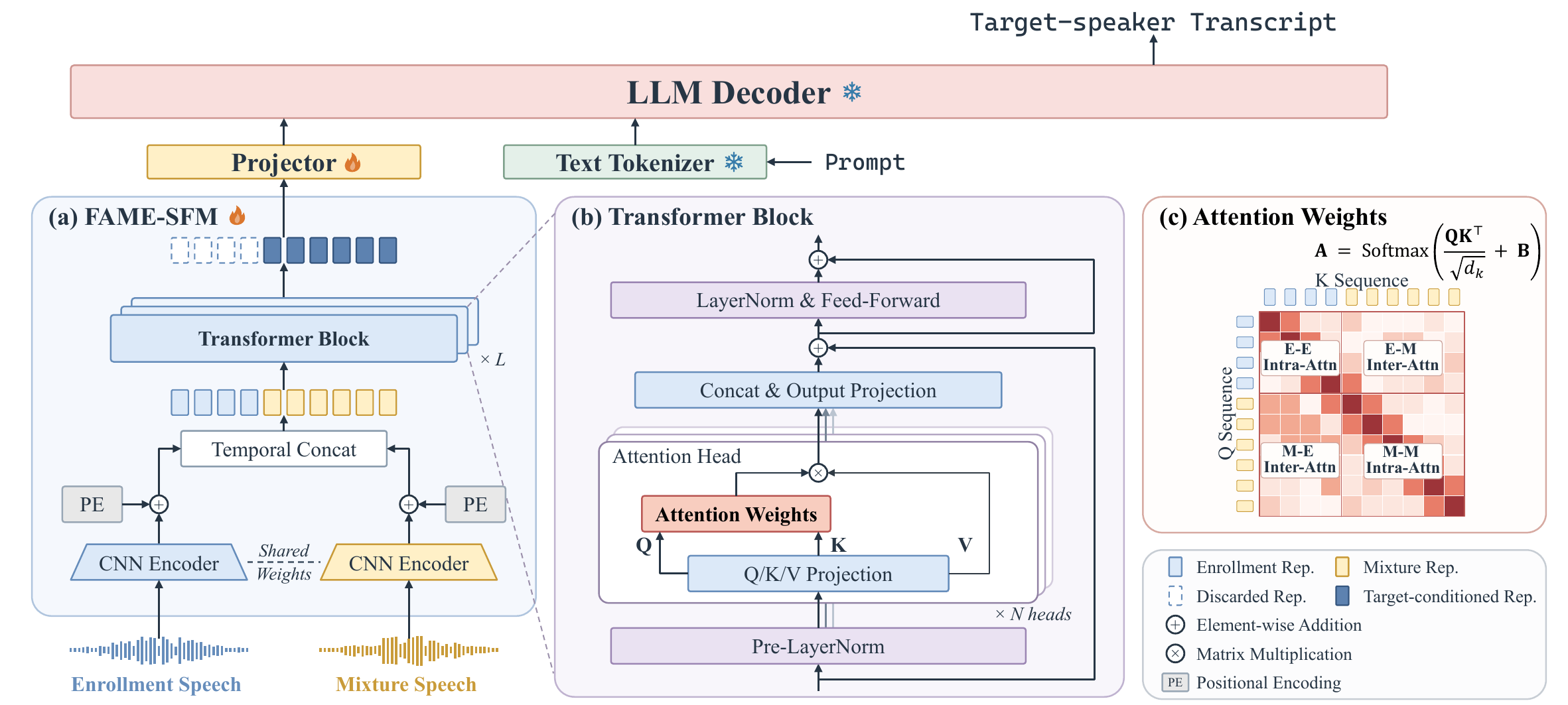}
  \caption{Overview of FAME with PEMA for enrollment-conditioned TS-ASR, illustrated using WavLM; other SFMs follow a similar design. (a) Enrollment and mixture representations are concatenated and jointly encoded by the SFM. (b) Transformer block reusing pretrained multi-head self-attention for enrollment--mixture interaction. (c) Schematic illustration of the attention weights in (b), showing intra- and inter-segment interactions, with block labels following the query--key order.}
  \label{fig:fame_framework}
\end{figure*}

\subsection{Overview}

As illustrated in Fig.~\ref{fig:fame_framework}, FAME (Foundation model Adaptation for Enrollment--Mixture Encoding) adapts SFMs for TS-ASR. All SFM variants use the frozen large language model (LLM) decoder from Qwen3-ASR-1.7B\footnote{\url{https://huggingface.co/Qwen/Qwen3-ASR-1.7B}} as the transcription backend. Given mixture speech $\mathbf{M}$ and enrollment speech $\mathbf{E}$ from the target speaker,\footnote{$\mathbf{M}$ and $\mathbf{E}$ denote normalized waveforms for HuBERT and WavLM, and log-Mel filterbank features for the Whisper and AuT encoders.} the adapted SFM serves as the speech encoder, jointly processing both inputs to produce target-speaker-conditioned representations:
\begin{equation}
    \mathbf{H}_{\mathrm{tgt}}
    = \mathcal{E}_{\theta}(\mathbf{M},\mathbf{E}).
\end{equation}
A projector $\mathcal{P}_{\phi}$ maps these representations
into the input embedding space of a frozen LLM decoder
$\mathcal{D}_{\psi}$, which autoregressively generates
the target transcript:
\begin{equation}
    \hat{Y}
    = \mathcal{D}_{\psi}\!\left(
        \mathcal{P}_{\phi}(\mathbf{H}_{\mathrm{tgt}})
      \right).
\end{equation}
Here, $\theta$ and $\phi$ denote the trainable parameters
of the encoder and projector, respectively, while $\psi$
denotes the frozen decoder parameters.

\subsection{Prefix-Based Enrollment--Mixture Attention}
\label{sec:pema}

Enrollment and mixture speech share the same modality, making them suitable for joint modeling in a shared latent space. We first process the two inputs independently using the convolutional feature extractor $f_{\mathrm{cnn}}$ in the SFM with shared parameters:
\begin{equation}
\begin{aligned}
    \mathbf{H}_{\mathrm{E}} &= f_{\mathrm{cnn}}(\mathbf{E}) \in \mathbb{R}^{T_{\mathrm{E}} \times d}, \\
    \mathbf{H}_{\mathrm{M}} &= f_{\mathrm{cnn}}(\mathbf{M}) \in \mathbb{R}^{T_{\mathrm{M}} \times d},
\end{aligned}
\end{equation}
where $T_{\mathrm{E}}$ and $T_{\mathrm{M}}$ denote the sequence lengths after convolutional subsampling, and $d$ is the hidden dimension. We apply the positional encoding scheme of the corresponding backbone to each sequence and concatenate them along the temporal dimension:
\begin{equation}
    \mathbf{Z}^{(0)} = \left[\operatorname{Pos}(\mathbf{H}_{\mathrm{E}}); \operatorname{Pos}(\mathbf{H}_{\mathrm{M}})\right] \in \mathbb{R}^{(T_{\mathrm{E}} + T_{\mathrm{M}})\times d},
\end{equation}
where $[\,\cdot\,;\,\cdot\,]$ denotes temporal concatenation. The concatenated sequence is processed by $L$ pretrained Transformer blocks in the SFM:
\begin{equation}
    \mathbf{Z}^{(\ell)} = \mathcal{B}_{\ell}\left(\mathbf{Z}^{(\ell-1)}\right), \qquad \ell=1,\ldots,L.
\end{equation}
At each layer, the output can be partitioned into enrollment and mixture sequences:
\begin{equation}
    \mathbf{Z}^{(\ell)} = \left[\mathbf{H}_{\mathrm{E}}^{(\ell)}; \mathbf{H}_{\mathrm{M}}^{(\ell)}\right].
\end{equation}
The self-attention mechanism allows the two sequences to exchange information throughout the speech encoder. Since the Transformer blocks preserve temporal indices, we retain only the mixture positions from the final output as target-speaker-conditioned representations:
\begin{equation}
    \mathbf{H}_{\mathrm{tgt}} = \mathbf{H}_{\mathrm{M}}^{(L)}.
\end{equation}
The enrollment positions are discarded, and $\mathbf{H}_{\mathrm{tgt}}$ is used for subsequent transcription.

To illustrate the information flow in PEMA, we consider a single attention head and omit the layer index. Shared linear projections produce queries, keys, and values:
\begin{equation}
\begin{aligned}
    \mathbf{Q} &= \mathbf{Z}\mathbf{W}_{Q} = \begin{bmatrix} \mathbf{Q}_{\mathrm{E}} \\ \mathbf{Q}_{\mathrm{M}} \end{bmatrix}, \\
    \mathbf{K} &= \mathbf{Z}\mathbf{W}_{K} = \begin{bmatrix} \mathbf{K}_{\mathrm{E}} \\ \mathbf{K}_{\mathrm{M}} \end{bmatrix}, \\
    \mathbf{V} &= \mathbf{Z}\mathbf{W}_{V} = \begin{bmatrix} \mathbf{V}_{\mathrm{E}} \\ \mathbf{V}_{\mathrm{M}} \end{bmatrix}.
\end{aligned}
\end{equation}

The attention weight matrix can be partitioned into four blocks:
\begin{equation}
\label{eq:pema_attention_blocks}
    \mathbf{A} = \operatorname{softmax}_{\mathrm{row}}(\frac{\mathbf{Q}\mathbf{K}^{\top}}{\sqrt{d_k}} + \mathbf{B})
    = \begin{bmatrix}
        \mathbf{A}_{\mathrm{EE}} & \mathbf{A}_{\mathrm{EM}} \\
        \mathbf{A}_{\mathrm{ME}} & \mathbf{A}_{\mathrm{MM}}
    \end{bmatrix},
\end{equation}
where $d_k$ is the head dimension and $\mathbf{B}$ denotes any positional bias or attention mask used by the backbone. For the block matrix on the right-hand side, the first subscript identifies the query sequence, and the second identifies the key/value sequence. The row-wise softmax is applied jointly over all enrollment and mixture key positions, rather than independently within each block. The outputs at enrollment and mixture positions are
\begin{equation}
    \begin{bmatrix}
        \mathbf{O}_{\mathrm{E}} \\
        \mathbf{O}_{\mathrm{M}}
    \end{bmatrix}
    = \mathbf{A}\mathbf{V}
    =
    \begin{bmatrix}
        \mathbf{A}_{\mathrm{EE}}\mathbf{V}_{\mathrm{E}}
        + \mathbf{A}_{\mathrm{EM}}\mathbf{V}_{\mathrm{M}} \\
        \mathbf{A}_{\mathrm{ME}}\mathbf{V}_{\mathrm{E}}
        + \mathbf{A}_{\mathrm{MM}}\mathbf{V}_{\mathrm{M}}
    \end{bmatrix}.
\end{equation}

In \eqref{eq:pema_attention_blocks}, $\mathbf{A}_{\mathrm{EE}}$ and $\mathbf{A}_{\mathrm{MM}}$ correspond to E-E and M-M intra-attention, respectively, and perform within-sequence contextual modeling. The blocks $\mathbf{A}_{\mathrm{EM}}$ and $\mathbf{A}_{\mathrm{ME}}$ correspond to E-M and M-E inter-attention, respectively, and enable cross-sequence interaction. In E-M inter-attention, enrollment queries retrieve information from the mixture, allowing enrollment representations to adapt to the current acoustic context. Unlike a fixed speaker embedding extracted independently of the mixture, these representations can evolve with the mixture and provide context-dependent conditioning in subsequent layers. In M-E inter-attention, mixture queries retrieve enrollment information, providing direct access to target-speaker cues. Through repeated interaction and target-transcript supervision, the encoder learns to preserve target-relevant content while reducing the influence of interfering speech. After cross-sequence interaction, representations at both enrollment and mixture positions may contain information from the other sequence. In this way, intra-attention in subsequent layers can further propagate and integrate the exchanged information within each sequence, potentially supporting target-speaker modeling beyond within-sequence contextual modeling alone. Our ablation experiments show that M-E inter-attention is essential for target-speaker recognition, while E-M inter-attention provides additional improvements.

PEMA reuses the pretrained self-attention projections, feed-forward networks, and other existing SFM components without introducing dedicated cross-attention layers or an additional speaker encoder. Instead, it adapts the input organization to exploit the backbone's pretrained speech modeling capabilities for joint enrollment--mixture encoding.

\subsection{Projection and Frozen LLM Decoding}
\label{sec:decoding}

A projector $\mathcal{P}_{\phi}$ maps the target-speaker-conditioned
encoder representations
$\mathbf{H}_{\mathrm{tgt}} \in
\mathbb{R}^{T_{\mathrm{M}} \times d}$
to the LLM input embedding space while reducing the sequence
length through non-overlapping four-frame stacking:
\begin{equation}
    \mathbf{U}
    = \mathcal{P}_{\phi}(\mathbf{H}_{\mathrm{tgt}})
    \in \mathbb{R}^{T_{\mathrm{U}} \times d_{\mathrm{LLM}}},
    \qquad
    T_{\mathrm{U}}
    = \left\lceil \frac{T_{\mathrm{M}}}{4} \right\rceil,
\end{equation}
where $d$ and $d_{\mathrm{LLM}}$ denote the
encoder output dimension and the LLM embedding dimension,
respectively.

The projector applies layer normalization to each encoder
frame, concatenates every four consecutive normalized frames,
and transforms the resulting representations using a two-layer
MLP with a GELU activation:
\begin{equation}
\begin{aligned}
    \widetilde{\mathbf{h}}_t
    &= \operatorname{LN}(\mathbf{h}_t),
    && 1 \leq t \leq T_{\mathrm{M}}, \\
    \mathbf{r}_j
    &= \operatorname{Concat}\!\left(
        \widetilde{\mathbf{h}}_{4j-3},
        \widetilde{\mathbf{h}}_{4j-2},
        \widetilde{\mathbf{h}}_{4j-1},
        \widetilde{\mathbf{h}}_{4j}
    \right),
    && 1 \leq j \leq T_{\mathrm{U}}, \\
    \mathbf{u}_j
    &= \operatorname{GELU}\!\left(
        \mathbf{r}_j \mathbf{W}_1 + \mathbf{b}_1
    \right)\mathbf{W}_2 + \mathbf{b}_2.
\end{aligned}
\end{equation}
Here, $\mathbf{h}_t$ is the $t$-th row of
$\mathbf{H}_{\mathrm{tgt}}$, and normalized frame vectors
with indices greater than $T_{\mathrm{M}}$ are defined as
zero vectors to complete the final stack.
The weight matrices are
$\mathbf{W}_1 \in
\mathbb{R}^{4d \times d_{\mathrm{hid}}}$
and
$\mathbf{W}_2 \in
\mathbb{R}^{d_{\mathrm{hid}} \times d_{\mathrm{LLM}}}$,
with row bias vectors
$\mathbf{b}_1 \in \mathbb{R}^{1 \times d_{\mathrm{hid}}}$
and
$\mathbf{b}_2 \in \mathbb{R}^{1 \times d_{\mathrm{LLM}}}$.
The rows $\mathbf{u}_j$ form $\mathbf{U}$.

The projected representations replace the audio placeholder
token embeddings in the LLM input sequence.
Given a task prompt $P$, the LLM generates the transcript
autoregressively:
\begin{equation}
    p_{\psi}(Y \mid \mathbf{U}, P)
    =
    \prod_{n=1}^{N}
    p_{\psi}\!\left(
        y_n \mid P, \mathbf{U}, y_{<n}
    \right).
\end{equation}
During target-speaker training, both the pretrained projector
parameters $\phi$ and the LLM parameters $\psi$ remain frozen,
while the speech encoder is optimized through these frozen
modules. FAME incorporates target-speaker conditioning within
the speech encoder, and the LLM decodes the resulting
conditioned representations into the target-speaker transcript.

\subsection{Enrollment--Mixture Cross-Attention}
\label{sec:cross_attention}

\begin{figure}[t]
    \centering
    \includegraphics[width=\columnwidth]{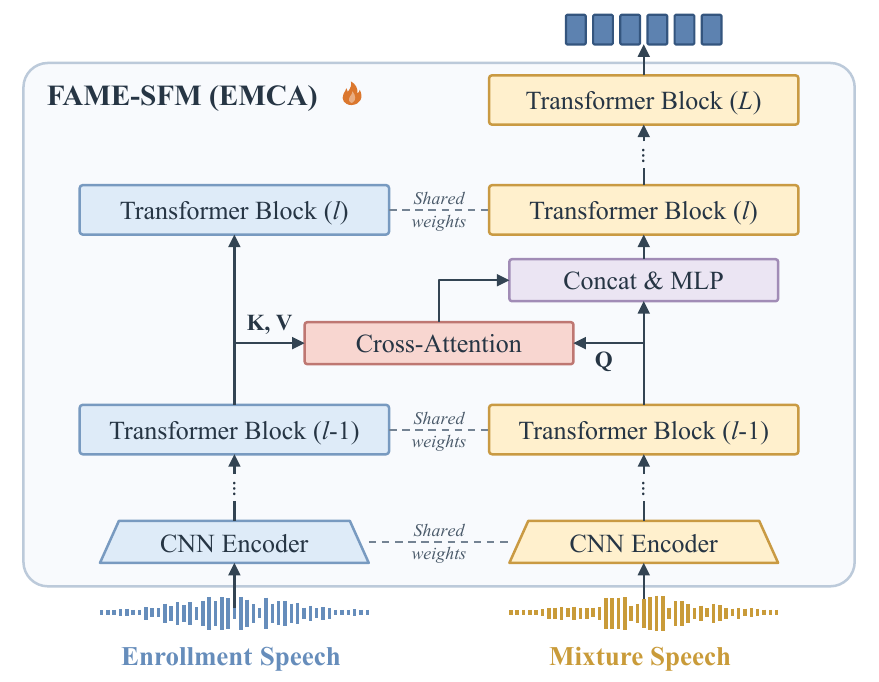}
    \caption{FAME with EMCA. The enrollment and mixture branches share CNN encoder weights and the weights of corresponding Transformer blocks. At layer~$\ell$, the mixture branch supplies the queries, and the enrollment branch supplies the keys and values.}
    \label{fig:fame-emca}
\end{figure}

Besides PEMA, we consider enrollment--mixture cross-attention (EMCA), illustrated in Fig.~\ref{fig:fame-emca}, to examine how different SFMs respond to different enrollment-conditioning mechanisms. Following the implementation of SE-DiCoW\cite{se-dicow}, enrollment information is injected into the mixture stream before each pretrained Transformer block.

Enrollment and mixture speech are independently processed by the shared convolutional feature extractor and positional encoding modules. Before block $\ell$, cross-attention retrieves enrollment information using the mixture representations as queries:
\begin{equation}
\begin{aligned}
    \mathbf{C}^{(\ell)}
    = \operatorname{CrossAttn}_{\ell}\big(
        Q=\mathbf{H}_{\mathrm{M}}^{(\ell-1)}; 
        K, V=\mathbf{H}_{\mathrm{E}}^{(\ell-1)}
    \big).
\end{aligned}
\end{equation}
The attention output is concatenated with the mixture representations along the hidden dimension and fused through a two-layer MLP with a residual connection:
\begin{equation}
\begin{aligned}
    \widetilde{\mathbf{H}}_{\mathrm{M}}^{(\ell-1)}
    =
    \mathbf{H}_{\mathrm{M}}^{(\ell-1)}
    + 
    \operatorname{MLP}_{\ell}\left(
        \left[
            \mathbf{C}^{(\ell)}
            \mathbin{\|}
            \mathbf{H}_{\mathrm{M}}^{(\ell-1)}
        \right]
    \right),
\end{aligned}
\end{equation}
where $\|$ denotes feature-wise concatenation, and the MLP maps $2d$-dimensional features back to $d$.

The conditioned mixture stream and the enrollment stream then pass independently through the same pretrained Transformer block:
\begin{equation}
\begin{aligned}
    \mathbf{H}_{\mathrm{M}}^{(\ell)}
    &= \mathcal{B}_{\ell}\left(
        \widetilde{\mathbf{H}}_{\mathrm{M}}^{(\ell-1)}
    \right), \\
    \mathbf{H}_{\mathrm{E}}^{(\ell)}
    &= \mathcal{B}_{\ell}\left(
        \mathbf{H}_{\mathrm{E}}^{(\ell-1)}
    \right).
\end{aligned}
\end{equation}
Only the final mixture representations are retained for projection and LLM-based transcription. Unlike PEMA, this variant models the two sequences separately and injects enrollment information through explicit cross-attention; the enrollment stream does not receive mixture information.

\subsection{Speaker Error Rate}
Although word error rate (WER) measures transcription errors relative to the target reference, it does not explicitly distinguish speaker selection failures from recognition errors made while transcribing the correct speaker. To complement WER, we define a sample-level speaker error rate (SER) based on the relative agreement between the model output and the reference transcripts of the speakers present in the mixture.

For the $i$-th evaluation sample, let $\hat{Y}_i$ denote the model-generated transcript, $R_i^{\mathrm{tgt}}$ the target-speaker reference transcript, and $R_{i,k}^{\mathrm{int}}$ the reference transcript of the $k$-th interfering speaker, where $k \in \{1,\ldots,K_i\}$ and $K_i \geq 1$. We treat the model output as the hypothesis and independently compute its WER against each speaker's reference:
\begin{equation}
\begin{aligned}
w_i^{\mathrm{tgt}}
&= \operatorname{WER}\!\left(\hat{Y}_i, R_i^{\mathrm{tgt}}\right), \\
w_{i,k}^{\mathrm{int}}
&= \operatorname{WER}\!\left(\hat{Y}_i, R_{i,k}^{\mathrm{int}}\right).
\end{aligned}
\label{eq:ser_wer}
\end{equation}
Here, $\operatorname{WER}(\hat{Y},R)$ denotes the word error rate computed using $\hat{Y}$ as the hypothesis and $R$ as the reference. Each comparison is normalized by the number of words in its respective reference transcript. Speaker selection is considered correct only if the target reference yields a strictly lower WER than every interfering-speaker reference:
\begin{equation}
w_i^{\mathrm{tgt}}
<
\min_{1 \leq k \leq K_i}
w_{i,k}^{\mathrm{int}}.
\label{eq:ser_correct}
\end{equation}
Accordingly, SER is defined as the percentage of evaluation samples that fail to satisfy this condition:
\begin{equation}
\operatorname{SER}
=
\frac{1}{N}
\sum_{i=1}^{N}
\mathbb{I}\!\left[
w_i^{\mathrm{tgt}}
\geq
\min_{1 \leq k \leq K_i}
w_{i,k}^{\mathrm{int}}
\right]
\times 100\%,
\label{eq:ser}
\end{equation}
where $N$ is the number of evaluation samples and $\mathbb{I}[\cdot]$ denotes the indicator function. 

A lower SER indicates more accurate target-speaker selection. Although this transcript-based metric may be affected by recognition errors and lexical overlap between speakers, it provides a useful indication of speaker selection performance in our experiments and helps attribute transcription errors to speaker confusion versus recognition errors.

\section{Probing Methodology}

\begin{figure}[t]
    \centering
    \includegraphics[width=\columnwidth]{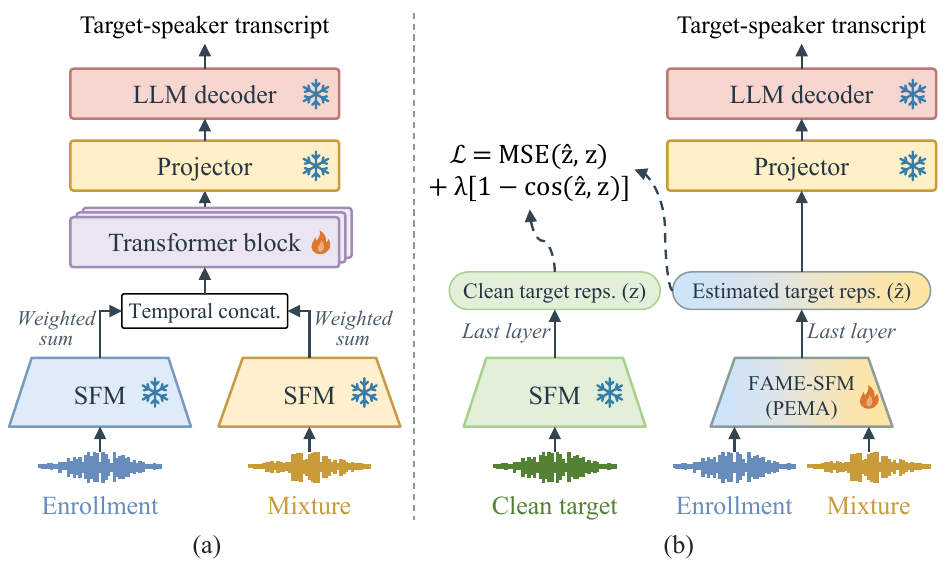}
    \caption{Experiments for analyzing pretrained representations and encoder adaptation. (a) Frozen-representation TS-ASR. A downstream fusion module learns target-speaker conditioning from enrollment and mixture representations extracted by a frozen SFM, with a frozen LLM decoder providing transcription. (b) Dynamic target-speaker representation extraction. The adapted SFM is trained to align mixture-derived target-speaker representations with clean target-speech representations from the original frozen SFM. A frozen projector and LLM decoder evaluate the resulting representations through transcription.}
    \label{fig:fame-analysis}
\end{figure}

To investigate why SFMs exhibit marked performance disparities on TS-ASR under identical adaptation architectures, we design two categories of probing experiments.
\subsection{Static Representation Probing}
Following prior work on evaluating layer-wise representation accessibility in SFMs, we design three TS-ASR-related probing tasks at different granularities, including overlapped speaker identification (SID), overlapped phoneme recognition (PR), and speech separation (SS). 

For overlapped SID, the probe pools representations along the temporal dimension into a single frame, applies normalization, and passes the result through a linear classifier; we select the top-two predicted classes and count a prediction as correct only when both speakers are correctly identified. For overlapped PR, the probe consists of a linear projection, layer normalization, two BiLSTM layers, and two parallel linear output heads, each predicting a phoneme sequence for one speaker. We train the probe using an utterance-level permutation-invariant training (PIT) objective with connectionist temporal classification (CTC) loss. Phoneme targets use the phoneme inventory adopted in SUPERB. For SS, we adopt the same probe setup as SUPERB. We conduct probing on both individual SFM layers and a learnable weighted sum across all layers.

Additionally, we conduct a frozen-representation TS-ASR probing experiment, as illustrated in Fig.~\ref{fig:fame-analysis}(a). A single frozen pretrained SFM extracts representations from both the enrollment and mixture speech, which are concatenated along the temporal dimension and passed through a two-layer Transformer fusion module before being fed into a frozen LLM decoder for recognition. Only the fusion module is updated during training, using a standard cross-entropy (CE) loss computed over the target text tokens generated by the LLM.

\subsection{Dynamic Target-Speaker Representation Extraction} 
To further isolate the benefits of unfreezing SFMs and leveraging pretrained speech modeling capabilities, we impose explicit constraints within the final-layer representation space, as illustrated in Fig.~\ref{fig:fame-analysis}(b). Specifically, the target-speaker-conditioned representation produced by the PEMA-adapted SFM is aligned with a reference representation (extracted by the original unmodified SFM from clean target utterances) via a combined loss of mean squared error (MSE) and cosine distance. To evaluate the information fidelity of the estimated representations, we feed them directly into a frozen projector and LLM decoder without further fine-tuning, measuring the resulting WER and SER.

\begin{table}[t]
    \caption{Single-speaker ASR results on LibriSpeech \texttt{test-clean} with different frozen speech foundation models.}
  \label{tab:librispeech_test_clean_frozen_sfm}
  \centering
  \small
  \begin{tabular}{@{}lc@{}}
    \toprule
    \textbf{SFM} & \textbf{WER (\%)} $\downarrow$ \\
    \midrule
    HuBERT         & 2.00 \\
    WavLM          & 1.86 \\
    Whisper Encoder       & 1.99 \\
    AuT Encoder  & 1.65 \\
    \bottomrule
  \end{tabular}
\end{table}

\definecolor{FAMEHighlight}{HTML}{E3ECFF}

\begin{table*}[t]
  \caption{Target-speaker ASR performance on the \textbf{test sets}. Results are reported as \textbf{WER (\%)}\,\(\downarrow\) / \textbf{SER (\%)}\,\(\downarrow\). For each column and metric, first-place results, including ties, are boldfaced, and second-place results, including ties, are underlined.}
  \label{tab:prefix_backbone_results}
  \centering\small
  \setlength{\tabcolsep}{2.5pt}
  \renewcommand{\arraystretch}{1.25}
  \setlength{\aboverulesep}{0pt}
  \setlength{\belowrulesep}{0pt}
  \newcommand{\werser}[2]{\makebox[2.35em][r]{#1}\,/\,\makebox[2.35em][l]{#2}}
  \begin{tabularx}{\textwidth}{l|*{7}{>{\centering\arraybackslash}X}}
    \toprule
    \multirow{2}{*}{\textbf{Model}} & \multicolumn{2}{c}{\textbf{Libri2Mix}} & \multicolumn{2}{c}{\textbf{Libri3Mix}} & \multicolumn{2}{c}{\textbf{LibriSpeechMix}} & \multirow{2}{*}{\textbf{Overall}} \\
    \cmidrule(lr){2-3}\cmidrule(lr){4-5}\cmidrule(lr){6-7}
    & \textbf{clean} & \textbf{both} & \textbf{clean} & \textbf{both} & \textbf{2mix} & \textbf{3mix} & \\
    \midrule
    Xiaomi-CocktailASR-1 w/o CoT & \werser{2.69}{0.08} & \werser{6.99}{0.48} & \werser{9.43}{1.03} & \werser{19.86}{4.29} & \werser{\underline{2.23}}{0.27} & \werser{3.43}{0.67} & \werser{8.17}{1.35} \\
    Xiaomi-CocktailASR-1 w/ CoT & \werser{2.76}{0.12} & \werser{6.93}{0.30} & \werser{9.56}{1.01} & \werser{19.84}{4.16} & \werser{2.25}{0.29} & \werser{3.34}{0.66} & \werser{8.18}{1.29} \\
    SE-DiCoW w/ DiariZen & \werser{4.05}{1.50} & \werser{9.25}{1.80} & \werser{30.85}{36.13} & \werser{36.54}{36.58} & \werser{3.00}{0.90} & \werser{22.06}{26.36} & \werser{20.04}{20.56} \\
    SQ-Whisper & \werser{6.59}{2.22} & \werser{15.21}{3.47} & \werser{17.98}{6.30} & \werser{33.17}{11.49} & \werser{6.28}{2.39} & \werser{12.78}{5.79} & \werser{16.56}{5.85} \\
    \midrule
    FAME-HuBERT (PEMA) & \werser{\underline{2.36}}{0.15} & \werser{5.50}{0.23} & \werser{6.28}{0.51} & \werser{14.03}{2.60} & \werser{3.81}{1.74} & \werser{6.20}{3.24} & \werser{6.86}{1.51} \\
    \rowcolor{FAMEHighlight}
    FAME-WavLM (PEMA) & \werser{\textbf{2.05}}{\textbf{0.03}} & \werser{\textbf{4.74}}{\textbf{0.15}} & \werser{\textbf{4.14}}{\textbf{0.21}} & \werser{\textbf{10.59}}{\textbf{1.32}} & \werser{\textbf{1.97}}{\textbf{0.06}} & \werser{\textbf{2.55}}{\underline{0.52}} & \werser{\textbf{4.64}}{\textbf{0.45}} \\
    FAME-Whisper (PEMA) & \werser{2.76}{\textbf{0.03}} & \werser{7.07}{0.28} & \werser{6.34}{\underline{0.33}} & \werser{15.74}{2.23} & \werser{2.38}{\underline{0.10}} & \werser{\underline{3.16}}{\textbf{0.33}} & \werser{6.71}{\underline{0.65}} \\
    FAME-AuT (PEMA) & \werser{4.03}{1.33} & \werser{6.30}{\underline{0.20}} & \werser{8.13}{1.83} & \werser{14.74}{\underline{2.11}} & \werser{3.40}{1.13} & \werser{3.81}{1.04} & \werser{7.19}{1.36} \\
    \midrule
    FAME-HuBERT (EMCA) & \werser{2.50}{0.17} & \werser{6.36}{0.62} & \werser{7.45}{1.29} & \werser{17.12}{4.30} & \werser{2.35}{0.31} & \werser{3.80}{1.48} & \werser{7.19}{1.58} \\
    \rowcolor{FAMEHighlight}
    FAME-WavLM (EMCA) & \werser{\underline{2.36}}{0.27} & \werser{\underline{5.33}}{0.55} & \werser{\underline{5.63}}{1.23} & \werser{\underline{13.63}}{3.56} & \werser{2.42}{0.42} & \werser{4.12}{1.96} & \werser{\underline{6.04}}{1.52} \\
    FAME-Whisper (EMCA) & \werser{3.42}{0.42} & \werser{9.60}{1.37} & \werser{11.59}{2.48} & \werser{24.64}{6.20} & \werser{2.90}{0.52} & \werser{5.20}{1.76} & \werser{10.45}{2.44} \\
    FAME-AuT (EMCA) & \werser{4.54}{1.15} & \werser{12.36}{2.82} & \werser{13.76}{4.17} & \werser{29.13}{10.14} & \werser{3.74}{1.13} & \werser{6.49}{2.94} & \werser{12.68}{4.21} \\
    \bottomrule
  \end{tabularx}
\end{table*}

\begin{table}[t]
\caption{SFM parameter counts and forward-pass computational costs for a 10\,s mixture with a 4\,s enrollment utterance.}
  \label{tab:encoder_complexity}
  \centering\small
  \begin{tabular}{@{}llrr@{}}
    \toprule
    \textbf{Variant} & \textbf{SFM} & \textbf{Params. (M)} & \textbf{GFLOPs} \\
    \midrule
    \multirow{4}{*}{Vanilla} & HuBERT   & 315.4 & 383.9 \\
                            & WavLM   & 315.5 & 384.1 \\
                            & Whisper Encoder& 307.2 & 330.2 \\
                            & AuT Encoder           & 317.5 & 125.1 \\
    \midrule
    \multirow{4}{*}{PEMA}    & HuBERT   & 315.4 & 550.7 \\
                            & WavLM    & 315.5 & 550.9 \\
                            & Whisper Encoder & 307.2 & 476.0 \\
                            & AuT Encoder           & 317.5 & 175.8 \\
    \midrule
    \multirow{4}{*}{EMCA}    & HuBERT   & 449.7 & 570.4 \\
                            & WavLM    & 449.8 & 575.8 \\
                            & Whisper Encoder & 441.5 & 495.5 \\
                            & AuT Encoder           & 451.8 & 184.5 \\
    \bottomrule
  \end{tabular}
\end{table}

\section{Experimental Setup}

\subsection{Datasets}

We primarily evaluate our models on four synthetic multi-speaker benchmarks derived from LibriSpeech\cite{librispeech,librimix,librispeechmix}: Libri2Mix and Libri3Mix from LibriMix\footnote{\url{https://github.com/JorisCos/LibriMix}}, and LibriSpeechMix-2mix and LibriSpeechMix-3mix\footnote{\url{https://github.com/NaoyukiKanda/LibriSpeechMix}}. Libri2Mix and Libri3Mix contain two- and three-speaker mixtures, respectively, with substantial speech overlap. We use the 16-kHz \texttt{max} configuration, which preserves the full length of each source utterance without truncating longer utterances. Both \texttt{clean} and \texttt{both} conditions are considered: the former contains speech mixtures only, whereas the latter additionally includes WHAM! background noise. In LibriSpeechMix, source utterances are mixed with different temporal offsets, producing partially overlapping speech that more closely resembles conversational turn-taking. For evaluation on these synthetic benchmarks, enrollment speech\footnote{The enrollment manifests used in our experiments are available at \url{https://github.com/wangyushi2025/FAME/tree/main/manifests}.} is selected from the target speaker's utterance pool in the test split and truncated or zero-padded to a fixed duration of 4\,s.

To cover the overlap and noise conditions represented in these benchmarks, we dynamically generate training mixtures using LibriSpeech \texttt{train-clean-100} and \texttt{train-clean-360}, together with the WHAM! training noise set. Each mixture contains either two or three speakers, with equal probability. The overlap ratio is sampled uniformly from \([0.1, 0.9]\), and background noise is added with a probability of 0.5. During training, enrollment speech is randomly selected from the target speaker’s utterance pool in the training split and likewise truncated or zero-padded to 4\,s.

For the probing experiments on overlapped speaker identification (SID), overlapped phoneme recognition (PR), and speech separation (SS), we construct two-speaker training mixtures from LibriSpeech \texttt{train-clean-100}. Since SID requires a closed-set evaluation with the same speaker inventory during training and testing, we hold out 20\% of the training data for testing while retaining all speaker identities in the remaining training split. For PR and SS, we evaluate on the Libri2Mix \texttt{clean} test set in the \texttt{min} configuration, where mixtures are truncated to the length of the shorter source utterance. Finally, we fine-tune and evaluate our models on two real-world English multi-speaker meeting datasets, AMI-SDM\footnote{\url{https://groups.inf.ed.ac.uk/ami/corpus/}} and NOTSOFAR-1\footnote{\url{https://huggingface.co/datasets/microsoft/NOTSOFAR}}, to assess their effectiveness under realistic recording conditions.

\subsection{Training Strategy}
\label{sec:training}

To train FAME, we adopt a two-stage training procedure consisting of speech--language alignment followed by target-speaker adaptation.

\subsubsection{Speech--Language Alignment}
The first stage uses clean single-speaker speech--text pairs. Speech is processed by the original pretrained encoder without PEMA and mapped into the LLM input embedding space via the projector. We freeze both the speech encoder and the LLM, optimizing only the projector with an autoregressive cross-entropy loss. This stage establishes a clean cross-modal alignment prior to multi-talker adaptation.

\subsubsection{Target-Speaker Adaptation}
The second stage integrates PEMA or EMCA into the speech encoder and trains on triplets comprising mixture speech, target-speaker enrollment speech, and the target transcript. We freeze both the projector and the LLM, updating only the PEMA-augmented speech encoder (initialized from the pretrained weights) using the target-transcript cross-entropy loss. Although the projector and LLM parameters remain frozen, gradients backpropagate through them to guide the speech encoder in extracting target-speaker-conditioned representations that the fixed backend can directly transcribe. This end-to-end objective optimizes target-speaker recognition directly without requiring auxiliary waveform or feature reconstruction losses.

All experiments are conducted on two NVIDIA RTX 4090 (48\,GB) GPUs. For training the FAME framework, we use the AdamW optimizer with a linear learning rate warmup followed by cosine decay and a global batch size of 32 (achieved via gradient accumulation in the second stage). In Stage 1, we use a peak learning rate of $2 \times 10^{-4}$ and train for 40k steps. In Stage 2, the peak learning rate is lowered to $2 \times 10^{-5}$, and training proceeds with early stopping up to a maximum of 200k steps. For evaluation on real-world meeting benchmarks (AMI-SDM and NOTSOFAR-1), we further fine-tune the trained FAME model following the same training strategy as in Stage 2, updating only the speech encoder while keeping the projector and LLM decoder frozen. This fine-tuning is conducted for 30k steps with a peak learning rate of $2 \times 10^{-5}$ on a mixed corpus consisting of 70\% segmented real meeting recordings and 30\% simulated LibriSpeech mixtures from Stage 2.

\section{Experimental Results and Analysis}

Our experiments are organized into five parts. In Section~\ref{sec:single_speaker_asr}, we assess the performance of speech foundation models (SFMs) on single-speaker ASR. For the SFMs that require adaptation, we train only the projector while keeping both the encoder and the LLM decoder frozen. The results show that each SFM can be effectively paired with the LLM decoder. In Section~\ref{sec:ts_asr_results}, we adapt these SFMs to target-speaker ASR (TS-ASR) within FAME and compare them with several baselines. The best-performing FAME variant achieves the lowest WER on every test subset. In Section~\ref{sec:sfm_analysis}, we investigate why the SFMs differ in TS-ASR performance. Probing the frozen SFMs as static feature extractors reveals differences that are insufficient to explain the performance gaps in TS-ASR. Further experiments on target-speaker representation extraction reveal clearer differences among the SFMs when FAME uses their pretrained encoders to jointly process the enrollment and mixture speech. In Section~\ref{sec:attention_analysis}, we visualize the attention patterns in PEMA and use ablation experiments to assess how different attention pathways contribute to target-speaker recognition. Finally, Section~\ref{sec:real_world_multi_talker_asr} evaluates FAME on real-world meeting transcription.

\subsection{Single-Speaker ASR Results}
\label{sec:single_speaker_asr}

Before adapting the speech foundation models (SFMs) to target-speaker ASR (TS-ASR), we first connect each SFM as a speech encoder to the Qwen3-ASR-1.7B LLM decoder to establish single-speaker transcription capability. For HuBERT, WavLM, and Whisper, we train only the projector while keeping the encoder and decoder frozen. As shown in Table~\ref{tab:librispeech_test_clean_frozen_sfm}, this setup yields WERs of 1.86\% to 2.00\% on LibriSpeech \texttt{test-clean}. AuT is already integrated with the decoder in the original Qwen3-ASR-1.7B checkpoint. It requires no additional single-speaker ASR training and achieves the lowest WER of 1.65\%. The differences among backbones are considerably larger in the subsequent TS-ASR experiments. For example, WavLM and Whisper differ by 0.13 percentage points on LibriSpeech \texttt{test-clean}, whereas their PEMA variants differ by 2.07 percentage points in overall TS-ASR WER. These results suggest that recognition accuracy on clean single-speaker speech alone does not explain the performance gaps observed in TS-ASR.

\subsection{Target-Speaker ASR Results}
\label{sec:ts_asr_results}
Table~\ref{tab:prefix_backbone_results} reports the WER(\%)/SER(\%) of the baseline systems and FAME variants on the LibriMix and LibriSpeechMix test sets. The baselines include Xiaomi-CocktailASR-1\footnote{\url{https://huggingface.co/Ease3/Xiaomi-CocktailASR-1}} in standard and chain-of-thought (CoT) modes, SE-DiCoW\footnote{\url{https://huggingface.co/BUT-FIT/SE-DiCoW}} with DiariZen, and SQ-Whisper\footnote{\url{https://github.com/pengchengguo/espnet/tree/tswhisper}}. Within FAME, we compare four speech foundation models (SFMs) using PEMA and evaluate PEMA and EMCA as two enrollment--mixture interaction mechanisms.

FAME-WavLM (PEMA) achieves the best overall performance, with a WER of 4.64\% and an SER of 0.45\%. It obtains the lowest WER on all six test subsets and the lowest or joint-lowest SER on five of them. On LibriSpeechMix \texttt{3mix}, FAME-Whisper (PEMA) achieves the lowest SER of 0.33\%. PEMA also yields lower overall WER and SER than EMCA for both WavLM and AuT. For systems reporting both metrics, WER and SER generally vary in the same direction across test conditions. On LibriMix, increasing the number of concurrent speakers or adding background noise generally raises both error rates, indicating that more challenging acoustic conditions make both target-speaker selection and transcription more difficult.

The two decoding modes of Xiaomi-CocktailASR-1 perform similarly. Enabling CoT changes the overall WER from 8.17\% to 8.18\% and reduces the overall SER from 1.35\% to 1.29\%. The WER of each mode is within one percentage point of FAME-WavLM (PEMA) on Libri2Mix \texttt{clean} and both LibriSpeechMix subsets, with wider gaps on Libri2Mix \texttt{both} and both Libri3Mix subsets. SE-DiCoW achieves WERs of 4.05\% on Libri2Mix \texttt{clean} and 3.00\% on LibriSpeechMix \texttt{2mix}. Its performance degrades on all three subsets with three speakers, where the SER exceeds 26\%. One possible explanation is that diarization errors under three-speaker overlap affect both the estimation of target-speaker activity and the selection of self-enrollment segments. With cross-attention-based enrollment conditioning, the evaluated system still makes frequent speaker-selection errors in these conditions.

Table~\ref{tab:encoder_complexity} compares the parameter counts and forward-pass computational costs of the SFMs used in the FAME framework. The vanilla variants are the original pretrained encoders without TS-ASR adaptation. They have similar parameter counts, but AuT requires substantially fewer GFLOPs because its convolutional front-end outputs frames at 12.5~Hz, compared with 50~Hz for the other encoders, yielding shorter sequences for the subsequent layers. The vanilla encoders process a 10\,s mixture, whereas PEMA and EMCA additionally process a 4\,s enrollment utterance. PEMA introduces no additional parameters for enrollment--mixture interaction and instead reuses the pretrained self-attention layers, drawing on their pretrained speech modeling capabilities. Its computational cost increases because self-attention operates on the longer sequence formed by concatenating the enrollment and mixture frames. EMCA adds cross-attention and MLP modules, increasing the parameter count by approximately 134\,M per encoder. These modules use random or identity initialization. For the backbones evaluated with both methods, PEMA achieves lower overall WER and SER (Table~\ref{tab:prefix_backbone_results}) while using fewer parameters and GFLOPs than EMCA.

\subsection{Analysis of Speech Foundation Models}
\label{sec:sfm_analysis}

\begin{figure*}[t]
	\centering
	\includegraphics[width=\textwidth]{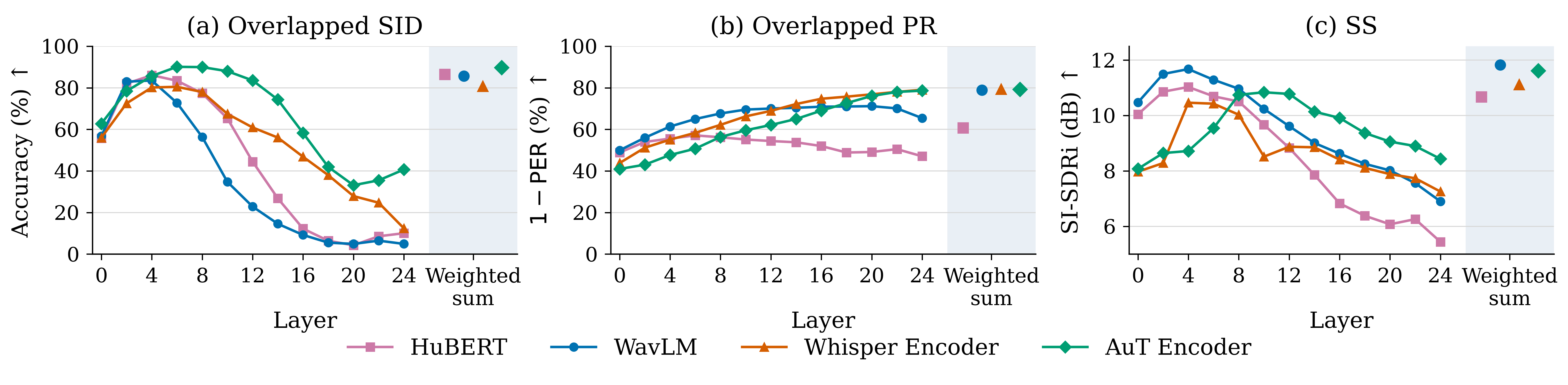}
	\caption{Static representation probing of frozen SFMs on (a) overlapped speaker identification, (b) overlapped phoneme recognition, and (c) speech separation. Results are shown for individual layers and a learnable weighted sum of all layers. Higher values indicate better performance for all metrics.}
	\label{fig:static_representation_probing}
\end{figure*}

\begin{table*}[t]
  \caption{TS-ASR performance across frozen SFMs with downstream fusion. Results are reported as \textbf{WER (\%)}\,$\downarrow$ / \textbf{SER (\%)}\,$\downarrow$.}
  \label{tab:tsasr_encoder_comparison}
  \centering\small
  \setlength{\tabcolsep}{2.5pt}
  \renewcommand{\arraystretch}{1.15}
  \newcommand{\encoderpair}[2]{\makebox[2.35em][r]{#1}\,/\,\makebox[2.35em][l]{#2}}
  \begin{tabularx}{\textwidth}{@{}l*{7}{>{\centering\arraybackslash}X}@{}}
    \toprule
    \multirow{2}{*}{\textbf{SFM}} & \multicolumn{2}{c}{\textbf{Libri2Mix}} & \multicolumn{2}{c}{\textbf{Libri3Mix}} & \multicolumn{2}{c}{\textbf{LibriSpeechMix}} & \multirow{2}{*}{\textbf{Overall}} \\
    \cmidrule(lr){2-3}\cmidrule(lr){4-5}\cmidrule(lr){6-7}
    & \textbf{clean} & \textbf{both} & \textbf{clean} & \textbf{both} & \textbf{2mix} & \textbf{3mix} & \\
    \midrule
    HuBERT  & \encoderpair{9.28}{0.53} & \encoderpair{25.70}{2.98} & \encoderpair{30.63}{6.31} & \encoderpair{49.70}{14.56} & \encoderpair{5.25}{0.52} & \encoderpair{10.53}{3.04} & \encoderpair{23.66}{5.46} \\
    WavLM  & \encoderpair{8.58}{0.68} & \encoderpair{19.02}{3.07} & \encoderpair{27.93}{7.64} & \encoderpair{43.18}{15.43} & \encoderpair{4.52}{0.73} & \encoderpair{9.72}{3.41} & \encoderpair{20.55}{6.05} \\
    Whisper Encoder & \encoderpair{6.30}{0.45} & \encoderpair{19.49}{3.13} & \encoderpair{31.81}{9.44} & \encoderpair{48.73}{17.89} & \encoderpair{3.92}{0.57} & \encoderpair{8.41}{2.66} & \encoderpair{21.86}{6.76} \\
    AuT Encoder   & \encoderpair{6.18}{0.20} & \encoderpair{16.95}{2.08} & \encoderpair{27.98}{6.10} & \encoderpair{43.63}{13.87} & \encoderpair{3.59}{0.27} & \encoderpair{7.71}{1.60} & \encoderpair{19.53}{4.81} \\
    \bottomrule
  \end{tabularx}
\end{table*}

\begin{table*}[t]
  \caption{TS-ASR performance using target-speaker representations learned through feature alignment. Results are reported as \textbf{WER (\%)}\,$\downarrow$ / \textbf{SER (\%)}\,$\downarrow$.}
  \label{tab:target_speaker_extraction}
  \centering\small
  \setlength{\tabcolsep}{2.5pt}
  \renewcommand{\arraystretch}{1.15}
  \newcommand{\retainedpair}[2]{\makebox[2.35em][r]{#1}\,/\,\makebox[2.35em][l]{#2}}
  \begin{tabularx}{\textwidth}{@{}l*{7}{>{\centering\arraybackslash}X}@{}}
    \toprule
    \multirow{2}{*}{\textbf{SFM}} & \multicolumn{2}{c}{\textbf{Libri2Mix}} & \multicolumn{2}{c}{\textbf{Libri3Mix}} & \multicolumn{2}{c}{\textbf{LibriSpeechMix}} & \multirow{2}{*}{\textbf{Overall}} \\
    \cmidrule(lr){2-3}\cmidrule(lr){4-5}\cmidrule(lr){6-7}
    & \textbf{clean} & \textbf{both} & \textbf{clean} & \textbf{both} & \textbf{2mix} & \textbf{3mix} & \\
    \midrule
    HuBERT  & \retainedpair{2.53}{0.07} & \retainedpair{5.79}{0.22} & \retainedpair{6.28}{0.50} & \retainedpair{13.72}{1.86} & \retainedpair{3.32}{1.00} & \retainedpair{4.41}{1.63} & \retainedpair{6.45}{0.95} \\
    WavLM   & \retainedpair{2.41}{0.08} & \retainedpair{5.31}{0.18} & \retainedpair{5.05}{0.38} & \retainedpair{11.74}{1.40} & \retainedpair{2.49}{0.42} & \retainedpair{4.08}{1.45} & \retainedpair{5.55}{0.72} \\
    Whisper Encoder & \retainedpair{2.93}{0.03} & \retainedpair{8.04}{0.23} & \retainedpair{7.06}{0.35} & \retainedpair{17.26}{1.68} & \retainedpair{2.97}{0.56} & \retainedpair{4.20}{1.10} & \retainedpair{7.59}{0.73} \\
    AuT Encoder    & \retainedpair{2.58}{0.12} & \retainedpair{6.24}{0.13} & \retainedpair{6.31}{0.35} & \retainedpair{13.95}{1.03} & \retainedpair{3.04}{1.06} & \retainedpair{4.09}{1.19} & \retainedpair{6.47}{0.67} \\
    \bottomrule
  \end{tabularx}
  \par
  \vspace{3pt}
  \noindent
  \begin{minipage}{\textwidth}
    \footnotesize
    \raggedright
    \textit{Note:} The LLM decoder is not involved in representation training. A small number of test samples yield empty transcripts or fail to generate EOS. Results are reported on the common subset for which all compared models produce non-empty transcripts and terminate with EOS.
    \par
  \end{minipage}
\end{table*}

Fig.~\ref{fig:static_representation_probing} presents static representation probing results on three tasks relevant to TS-ASR. These experiments assess the pretrained representation accessibility of different SFMs. For each frozen SFM, we evaluate both individual-layer representations and a learnable weighted sum of representations from all layers. The models exhibit broadly similar layer-wise trends. Overlapped SID and SS generally perform better in shallow or intermediate layers and deteriorate in deeper layers, whereas overlapped PR generally improves with depth, with HuBERT showing comparatively weaker performance. Although Whisper and AuT are text-supervised SFMs, representations from some of their layers retain speaker and acoustic information accessible to the probes, consistent with previous findings~\cite{whistress,where_does_the_sound_go}. With the weighted sum of all layers, the differences among models are generally modest, except for HuBERT on the PR task, and their rankings across the probing tasks do not consistently match the TS-ASR ranking in Table~\ref{tab:prefix_backbone_results}. These static probing results therefore provide a limited explanation for the TS-ASR performance gaps in the FAME framework. 

Table~\ref{tab:tsasr_encoder_comparison} further evaluates TS-ASR using frozen SFMs as static feature extractors. We separately compute learnable weighted sums of the enrollment and mixture representations across layers and fuse them in a downstream module for target-speaker conditioning. The overall WERs range from 19.53\% to 23.66\%, corresponding to a 21.1\% relative increase from the best to the worst model, compared with a 55.0\% relative increase across the corresponding PEMA models (4.64\%--7.19\%) in Table~\ref{tab:prefix_backbone_results}. The model ranking also changes under this setting. AuT achieves the lowest overall WER and SER with static representations, whereas WavLM performs best with PEMA. Overall, these results suggest that downstream fusion primarily draws on pretrained representation accessibility, while FAME more effectively uses pretrained speech modeling capabilities to achieve better TS-ASR performance.

Table~\ref{tab:target_speaker_extraction} presents the results of dynamic target-speaker representation extraction. The PEMA-adapted SFM extracts target-speaker-conditioned representations from the mixture, which are subsequently fed into the frozen LLM decoder. WER and SER jointly assess how effectively these representations support target-speaker transcription and selection. Compared with static feature extraction in Table~\ref{tab:tsasr_encoder_comparison}, this approach substantially improves TS-ASR performance, suggesting that adapting SFMs into enrollment-aware feature extractors can more effectively exploit their pretrained speech modeling capabilities.

WavLM achieves the lowest WER on all six test sets, with an overall WER of 5.55\%. Its advantage is particularly pronounced on the noisy Libri3Mix test set, where recognizing the target speaker requires handling both overlapping speech and background noise. This result is consistent with the potential benefits of WavLM's acoustically self-supervised pretraining with overlapping speech. The text-supervised SFMs, Whisper and AuT, yield higher overall WERs of 7.59\% and 6.47\%, respectively. However, the SER ranking differs: AuT achieves the lowest overall SER of 0.67\%, while WavLM and Whisper obtain comparable values of 0.72\% and 0.73\%. These results suggest that the differences in transcription accuracy cannot be attributed solely to speaker selection errors.

Taken together, Tables~\ref{tab:prefix_backbone_results} and \ref{tab:target_speaker_extraction} show that WavLM substantially outperforms the other SFMs when their pretrained speech modeling capabilities are exploited through target-speaker adaptation within FAME. In contrast, Fig.~\ref{fig:static_representation_probing} and Table~\ref{tab:tsasr_encoder_comparison} show that relying solely on static representations from frozen SFMs is insufficient for effective TS-ASR, while the SFMs exhibit similar pretrained representation accessibility on the probing tasks considered. These findings point to an intricate relationship between pretrained representation accessibility and TS-ASR performance after adaptation. The pretrained speech modeling capabilities exploited through task-specific adaptation may instead be more closely related to the pretraining paradigm: across different enrollment--mixture interaction mechanisms, the acoustically self-supervised WavLM consistently outperforms the text-supervised Whisper, one of the most prominent and powerful SFMs for ASR. These findings suggest that the overlapping-speech processing and speaker modeling capabilities acquired by WavLM during pretraining may provide an important foundation for its effective adaptation to TS-ASR.

\subsection{Attention Visualization and Ablation}
\label{sec:attention_analysis}
\begin{figure*}[t]
    \centering
    \includegraphics[width=\textwidth]{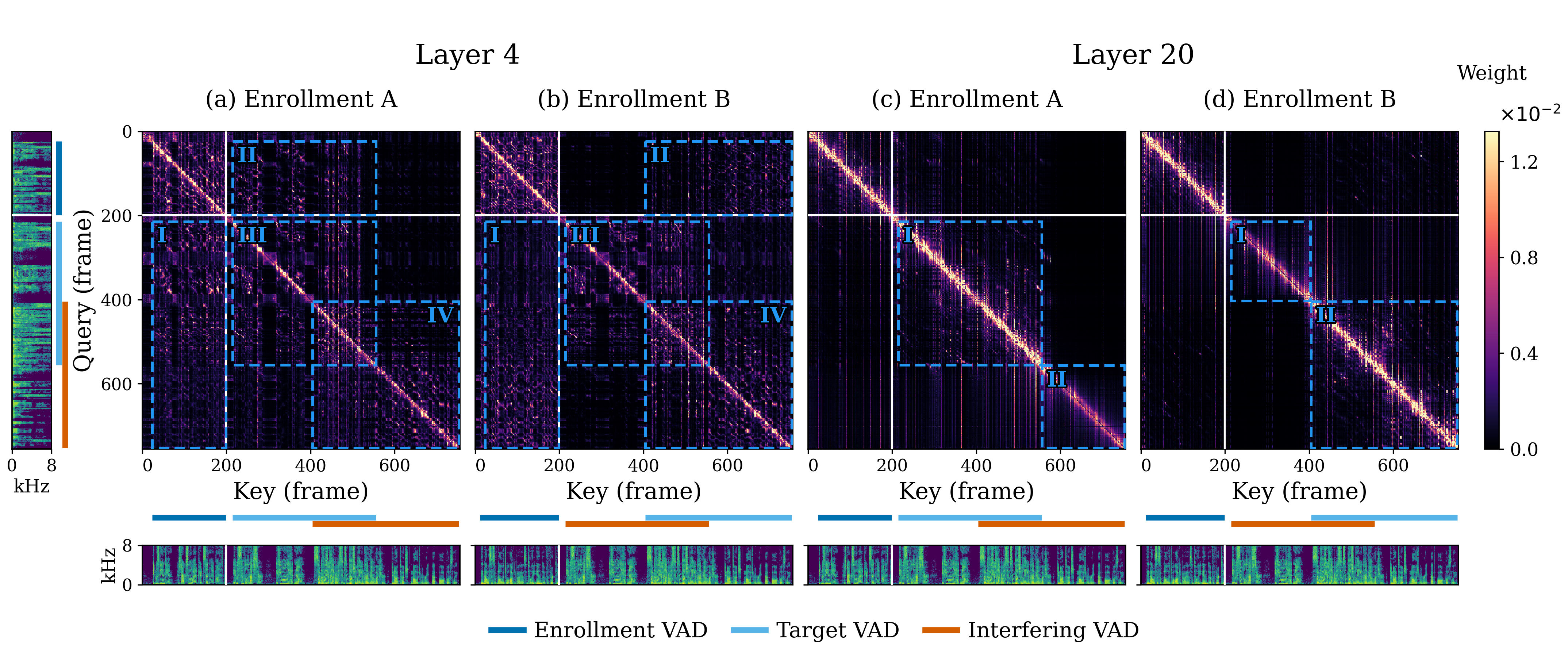}
    \caption{Attention weights of FAME-WavLM (PEMA), averaged across all heads in layers 4 and 20, for the same two-speaker mixture with enrollment from either speaker. White lines separate the enrollment and mixture segments along the query and key axes.}
    \label{fig:attention_map}
\end{figure*}

\begin{table*}[t]
  \caption{Attention-path masking ablation for FAME-WavLM (PEMA). Each cell reports \textbf{WER (\%)}\,$\downarrow$ / \textbf{SER (\%)}\,$\downarrow$. In each path label, the first segment supplies the queries and the second supplies the keys and values.}
  \label{tab:pema_attention_mask_ablation}
  \centering\small
  \setlength{\tabcolsep}{2.5pt}
  \renewcommand{\arraystretch}{1.15}
  \newcommand{\ablationpair}[2]{\makebox[2.35em][r]{#1}\,/\,\makebox[2.35em][l]{#2}}
  \begin{tabularx}{\textwidth}{@{}l*{7}{>{\centering\arraybackslash}X}@{}}
    \toprule
    \multirow{2}{*}{\textbf{Masked attention path}} & \multicolumn{2}{c}{\textbf{Libri2Mix}} & \multicolumn{2}{c}{\textbf{Libri3Mix}} & \multicolumn{2}{c}{\textbf{LibriSpeechMix}} & \multirow{2}{*}{\textbf{Overall}} \\
    \cmidrule(lr){2-3}\cmidrule(lr){4-5}\cmidrule(lr){6-7}
    & \textbf{clean} & \textbf{both} & \textbf{clean} & \textbf{both} & \textbf{2mix} & \textbf{3mix} & \\
    \midrule
    None (baseline) & \ablationpair{2.05}{0.03} & \ablationpair{4.74}{0.15} & \ablationpair{4.14}{0.21} & \ablationpair{10.59}{1.32} & \ablationpair{1.97}{0.06} & \ablationpair{2.55}{0.52} & \ablationpair{4.64}{0.45} \\
    E-M inter-attention & \ablationpair{8.99}{5.05} & \ablationpair{6.15}{1.00} & \ablationpair{20.44}{11.19} & \ablationpair{16.44}{4.84} & \ablationpair{9.76}{4.85} & \ablationpair{15.72}{8.82} & \ablationpair{13.81}{6.39} \\
    M-E inter-attention & \ablationpair{62.54}{50.00} & \ablationpair{65.07}{50.02} & \ablationpair{88.29}{66.68} & \ablationpair{91.77}{66.72} & \ablationpair{66.30}{50.08} & \ablationpair{92.35}{66.69} & \ablationpair{80.22}{60.03} \\
    Both inter-attention paths & \ablationpair{62.54}{50.00} & \ablationpair{65.07}{50.02} & \ablationpair{88.29}{66.68} & \ablationpair{91.77}{66.72} & \ablationpair{66.30}{50.08} & \ablationpair{92.35}{66.69} & \ablationpair{80.22}{60.03} \\
    \bottomrule
  \end{tabularx}
\end{table*}

Fig.~\ref{fig:attention_map} visualizes the attention weights of FAME-WavLM (PEMA) for the same speech mixture with two different enrollment utterances, one from each speaker. We average the attention weights across all heads within layers~4 and~20 to compare attention patterns at an early and a late stage of the SFM. The spectrograms on the left and below the heatmaps are aligned with the query and key axes, respectively. Frames 0--198 correspond to the 4\,s enrollment utterance, and the subsequent frames correspond to the mixture. The colored bars indicate voice activity in the enrollment utterance and the target and interfering speakers in the mixture. The solid white lines divide each heatmap into the four blocks defined in \eqref{eq:pema_attention_blocks}. The upper-left block corresponds to E-E intra-attention, where the enrollment supplies both queries and keys. In the lower-left M-E inter-attention block, mixture queries attend to enrollment keys, allowing information from the enrollment values to flow into the mixture representations. The remaining blocks can be interpreted analogously.

The layer-4 heatmaps in Fig.~\ref{fig:attention_map}(a) and (b) show distinct patterns in the regions outlined by blue dashed boxes. In region~I, M-E inter-attention extends across much of the mixture, consistent with mixture frames using the enrollment as a reference for identifying the target speaker. In region~II, E-M inter-attention is concentrated on mixture frames where the target speaker is active, with little weight assigned to frames containing only the interfering speaker. When the enrollment is switched to the other speaker, the high-weight band in region~II shifts along the key axis to the newly designated target speaker's active frames. This pattern suggests that enrollment representations selectively incorporate target-speaker information from the mixture. Within the M-M intra-attention block, regions~III and~IV broadly align with the activity spans of the two speakers. Attention weights are generally higher within each region and lower between them, suggesting that the model may organize mixture frames into groups associated with the two utterances.

At layer~20, shown in Fig.~\ref{fig:attention_map}(c) and (d), both E-M and M-E inter-attention blocks exhibit weaker attention weights than at layer~4. This pattern is consistent with target-speaker cues being incorporated earlier in the model. Within the M-M intra-attention block, attention is more concentrated near the diagonal, indicating that mixture frames attend primarily to nearby frames. The diagonal band is more pronounced over target-active regions (region~I in Fig.~\ref{fig:attention_map}(c) and region~II in Fig.~\ref{fig:attention_map}(d)) than over regions where only the interfering speaker is active (region~II in Fig.~\ref{fig:attention_map}(c) and region~I in Fig.~\ref{fig:attention_map}(d)). This shift with the choice of enrollment is consistent with the deeper layers preferentially integrating local context from the target speaker while suppressing interfering context.

To assess the roles of the two inter-attention paths in PEMA for TS-ASR, we perform a controlled inference-time ablation on the trained FAME-WavLM (PEMA) model. We vary which attention paths are masked while holding the model parameters, test inputs, and decoding configuration fixed. Specifically, we add an ablation mask $\mathbf{C}$ to every attention head in every layer and modify the attention computation in \eqref{eq:pema_attention_blocks} as follows.
\begin{equation}
\mathbf{A} =\operatorname{softmax}_{\mathrm{row}}\left( \frac{\mathbf{Q}\mathbf{K}^{\top}}{\sqrt{d_k}} + \mathbf{B}+ \mathbf{C}\right).
\label{eq:pema_attention_ablation}
\end{equation}
We set $\mathbf{C}_{ij}$ to $-\infty$ for the paths to be masked and to zero elsewhere. The masked paths receive zero attention weight after the softmax, while all other attention paths remain available.

Table~\ref{tab:pema_attention_mask_ablation} shows a clear asymmetry between the two paths. Masking E-M inter-attention increases the overall WER from 4.64\% to 13.81\% and the overall SER from 0.45\% to 6.39\%. Mixture frames can still access enrollment information through M-E inter-attention, and the degradation suggests that updating the enrollment representations with mixture context improves target-speaker selection and transcription. Masking M-E inter-attention raises the overall WER and SER to 80.22\% and 60.03\%, respectively. The SERs for two- and three-speaker mixtures approach 50\% and 66.7\%, respectively, close to the expected error rates under uniform random selection among the speakers in each mixture. Masking both paths yields the same results as masking M-E alone on every test set. Because masking M-E inter-attention already cuts off the flow of information from enrollment to mixture, any refinement of the enrollment representations through E-M inter-attention can no longer affect the mixture representations. These results identify M-E inter-attention as the critical path for conveying target-speaker cues from the enrollment to the mixture representations and suggest that E-M inter-attention helps refine those cues using mixture context, consistent with the analysis in Section~\ref{sec:pema}.

\subsection{Real-World Multi-Talker ASR}
\label{sec:real_world_multi_talker_asr}

\begin{table}[t]
  \caption{Real-world multi-talker ASR performance (\%). Best and second-best results are boldfaced and underlined, respectively, excluding the oracle diarization setting.}
  \label{tab:meeting_asr_results}
  \centering\small
  \setlength{\tabcolsep}{2pt}
  \renewcommand{\arraystretch}{1.2}
  \begin{tabularx}{\columnwidth}{@{}l*{4}{>{\centering\arraybackslash}X}@{}}
    \toprule
    \multirow{2}{*}{\textbf{Model}} & \multicolumn{2}{c}{\textbf{AMI-SDM}} & \multicolumn{2}{c}{\textbf{NOTSOFAR-1}} \\
    \cmidrule(lr){2-3}\cmidrule(lr){4-5}
    & \textbf{cpWER}$\downarrow$ & \textbf{tcpWER}$\downarrow$ & \textbf{cpWER}$\downarrow$ & \textbf{tcpWER}$\downarrow$ \\
    \midrule
    MOSS-TD & 21.50 & 22.76 & 27.04 & 27.89 \\
    Xiaomi-CocktailASR-1 & 22.57 & 23.53 & 32.87 & 33.84 \\
    SE-DiCoW & \textbf{17.22} & \textbf{18.09} & \underline{24.62} & \underline{25.68} \\
    FAME-WavLM (PEMA) & \underline{19.27} & \underline{19.87} & \textbf{23.12} & \textbf{23.62} \\
    \midrule
    \shortstack[l]{FAME-WavLM (PEMA)\\ \quad w/ oracle diarization} & 16.59 & 17.07 & 20.01 & 20.31 \\
    \bottomrule
  \end{tabularx}
\end{table}

To evaluate FAME on real-world multi-talker speech, we extend enrollment-conditioned TS-ASR to meeting transcription by treating each speaker independently as the target and combining the resulting speaker-specific transcripts. Directly processing long recordings with enrollment-conditioned TS-ASR models is challenging. We therefore use a diarization-assisted inference pipeline for both Xiaomi-CocktailASR-1 and FAME, with NVIDIA Nemotron-3-Diarization\footnote{\url{https://huggingface.co/nvidia/Nemotron-3-Diarization}} providing speaker activity information to organize long recordings into speaker-specific recognition requests.

We compare against MOSS-TD~\cite{moss}\footnote{\url{https://huggingface.co/OpenMOSS-Team/MOSS-Transcribe-Diarize}}, an end-to-end multi-talker ASR system built around an audio-language model that jointly produces transcriptions, speaker labels, and timestamps, and SE-DiCoW~\cite{se-dicow}, a segment-based system that injects diarization-derived conditioning into the speech encoder and additionally uses self-enrollment through cross-attention.

We initialize FAME from the FAME-WavLM (PEMA) checkpoint, which achieves the best overall performance in Table~\ref{tab:prefix_backbone_results}, and fine-tune it on the AMI-SDM and NOTSOFAR-1 training sets to reduce the distribution gap between synthetic mixtures and real-world recordings. As shown in Table~\ref{tab:meeting_asr_results}, the adapted model achieves competitive performance against established baselines trained on real-world speech. FAME outperforms MOSS-TD and Xiaomi-CocktailASR-1 on both datasets. Compared with SE-DiCoW, it achieves lower cpWER and tcpWER on NOTSOFAR-1, while remaining less accurate on AMI-SDM.

The final row reports FAME with oracle diarization as a reference. Replacing estimated diarization with oracle annotations reduces both cpWER and tcpWER on both test sets, indicating that diarization errors remain an important source of degradation.

\section{Conclusion}

We presented FAME, a straightforward and effective framework for adapting speech foundation models to enrollment-conditioned TS-ASR. Through PEMA, enrollment and mixture representations interact directly within the encoder's existing self-attention layers, enabling target-speaker conditioning through the reuse of pretrained speech modeling capabilities. Attention ablations demonstrate that mixture access to enrollment information is essential for target-speaker selection, while updating enrollment representations with mixture context further improves recognition. FAME-WavLM achieves the best overall WER and SER among the evaluated systems on LibriMix and LibriSpeechMix, and extends effectively to real-world meeting transcription on AMI-SDM and NOTSOFAR-1.

Our comparison across SFMs also highlights the importance of pretraining for target-speaker adaptation. WavLM consistently outperforms Whisper under both enrollment-conditioning mechanisms, supporting the value of acoustic self-supervision with exposure to overlapping speech. Frozen-representation probing reveals differences that only partially explain the performance gaps after adaptation, while task-specific encoder adaptation yields substantial improvements. These findings emphasize the importance of evaluating how effectively a pretrained model can adapt its speech modeling capabilities to speaker selection and overlapping-speech recognition. FAME demonstrates that a straightforward conditioning mechanism, combined with a suitable pretrained backbone, can deliver strong target-speaker recognition performance.

\bibliographystyle{IEEEtran}
\bibliography{ref}

\end{document}